\documentclass[conference]{IEEEtran}

\usepackage{amsmath,amssymb}
\usepackage{graphicx}
\usepackage{booktabs}
\usepackage{array}
\usepackage{cite}
\usepackage{url}

\usepackage{xspace}

\begin{document}
\lefthyphenmin=2\relax
\righthyphenmin=3\relax

\title{Confidence-Gated LLM Scheduling With Estimated Digital Twins for RIS-Assisted LEO Downlinks}

\author{\IEEEauthorblockN{Fitsum Debebe Tilahun
 and
Chung G. Kang}
\IEEEauthorblockA{School of Electrical Engineering, Korea University, Seoul, Republic of Korea\\
Email: \{fitsum\_debebe, ccgkang\}@korea.ac.kr
}} 

\maketitle

\begin{abstract}
Scheduling a reconfigurable intelligent surface (RIS) for a low-Earth-orbit satellite pass requires choosing codewords before their rates are known. An estimated digital twin (DT) combines satellite ephemeris, array physics, and feedback from deployed codewords to predict schedule performance. Sparse feedback can cause the DT to rank an inferior schedule first. We propose confidence-gated scheduling with an estimated twin and a large language model (CG-ET-LLM). The model generates bounded refinements of a deterministic fallback. The controller accepts a change only when the DT supports the predicted gain. After selected domain shifts, feedback received during the pass updates the DT and allows it to rank the same candidates again without another model call. Compared with directly deploying the top-ranked estimated-twin proposal, CG-ET-LLM improves mean oracle-normalized rate by 4.66 percentage points over the final 30 stationary passes and 5.19 points over 15 passes after an orbital-shell shift. With the same gate and synchronization rule, fixed and random refinements trail the proposed method by 5.61 and 5.43 points in stationary operation. A retrospective audit shows that the gate misses beneficial refinements more often than it accepts harmful ones.
\end{abstract}


\section{Introduction}
Low-Earth-orbit (LEO) constellations are increasingly considered for beyond-5G and 6G coverage, yet their direct satellite-to-user links can be severely blocked in dense urban deployments, especially at Ka band~\cite{kodheli2021,3gpp38811}. A ground reconfigurable intelligent surface (RIS) can mitigate this blockage by creating a controllable reflected path with passive phase-shifting elements~\cite{wu2019,wu2021,zheng2022}. As the satellite moves, the preferred RIS codeword changes. Selecting it slot by slot would require repeated channel acquisition or extensive codeword testing. We therefore study how to schedule a pass without knowing its complete codeword-rate map.

Fortunately, repeated passes provide useful structure: ephemeris is known in advance, while the RIS installation, panel-pose error, and much of the local environment vary more slowly; deployed codewords also return ACK/CQI-derived rates. These ingredients support a practical wireless DT~\cite{khan2022,lin2023,tao2024}, whose virtual side combines geometry and array physics with feedback from the physical link. Rather than replicating the full waveform, the DT acts as a \emph{virtual candidate evaluator}: proposed RIS schedules are tested numerically before deployment, and the measured outcome of the selected schedule updates the twin. Because only deployed codewords are observed, however, synchronization is partial and close candidates can be misranked.

An LLM complements this DT loop by expanding the candidate set explored in the digital domain. Prior work has used LLMs for wireless optimization and adaptation~\cite{yang2024,zhou2025,jiang2025,li2025}. Here, the LLM neither estimates raw CSI nor controls individual RIS elements; it proposes a small portfolio of structured pass-level schedules that are deterministically decoded and numerically screened by the DT. Expanding the portfolio creates an opportunity to improve service, but a small predicted gain may also reflect DT error.

When should the controller replace a reliable fallback with an LLM proposal? To study this decision, we compare \emph{Exact-Twin LLM}, which ranks a finite archive with the complete current simulated rate map, with \emph{ET-LLM}, which deploys the candidate ranked highest by the estimated DT. Retrospective rescoring reveals that estimation errors can reverse the ranking. We therefore propose \emph{CG-ET-LLM}, which generates refinements around a deterministic fallback and replaces it only when the estimated gain is sufficiently supported.

The main contributions are threefold. First, we formulate pass-level RIS scheduling as DT-enabled wireless optimization under an explicit operational information constraint. Second, we develop CG-ET-LLM, which combines structured LLM candidate generation, fallback-relative confidence checks, and selective same-pass DT synchronization. Third, matched stationary/domain-shift experiments and a retrospective audit compare privileged and practical DT-guided schemes, benchmark fixed and random candidate portfolios under the same gate, and quantify the improvement lost when the DT misranks candidates. Since CG-ET-LLM changes candidate representation, retrieval, gating, and synchronization jointly relative to ET-LLM, the reported gains are interpreted as end-to-end architecture gains rather than an isolated gate effect.

\section{System Model and Operational Scheduling Problem}
\subsection{RIS-Assisted LEO Pass Model}
We consider a LEO satellite at altitude $h$ serving $K$ single-antenna representative receivers in a compact blocked service area through a ground RIS with $N=N_xN_y$ reflecting elements. The receivers occupy orthogonal subbands and are treated as equal-weight service points, while a single RIS profile is shared by all receivers in each scheduling slot. Hence, the useful serving link is the cascaded satellite--RIS--receiver path; a direct satellite--receiver component is not exploited. The resulting model captures the central scheduling tradeoff: one RIS codeword must jointly support the representative receivers while the satellite geometry evolves during the pass.

A satellite pass $j$ is the portion of a LEO traversal that satisfies the elevation mask and remains visible from the useful RIS side. After sampling, the usable slots $t=1,\ldots,T_j$ satisfy $\epsilon_j(t)\geq\epsilon_{\min}$ and $\mathbf d_{\mathrm{sat},j}^{T}(t)\mathbf n_{\mathrm{RIS}}>\delta$, where $\epsilon_j(t)$ is the satellite elevation, $\mathbf d_{\mathrm{sat},j}(t)$ its unit direction from the RIS, $\mathbf n_{\mathrm{RIS}}$ the panel normal, and $\delta$ the minimum normal-direction projection. Ephemeris also provides the slant range $d_{\mathrm{SR},j}(t)$. A small persistent panel-pose mismatch is allowed and is later learned from deployed feedback.

Within each usable slot, the satellite--RIS channel is modeled as LoS-dominant Rician,

\begin{equation}
\begin{aligned}
\mathbf g_j(t)=\sqrt{\beta_{\mathrm{SR},j}(t)}\Bigg(&\sqrt{\frac{\kappa_1}{1+\kappa_1}}\,\mathbf a_N(\mathbf d_{\mathrm{sat},j}(t))\\
&+\sqrt{\frac{1}{1+\kappa_1}}\,\widetilde{\mathbf g}_j(t)\Bigg),
\end{aligned}
\label{eq:sr-channel}
\end{equation}
where $\beta_{\mathrm{SR},j}(t)\propto[\lambda/(4\pi d_{\mathrm{SR},j}(t))]^2$ is the range-dependent large-scale gain, $\kappa_1$ is the Rician factor, and $\widetilde{\mathbf g}_j(t)\sim\mathcal{CN}(\mathbf 0,\mathbf I_N)$ is diffuse fading, with $\mathbf I_N$ the $N\times N$ identity matrix and $\lambda$ the carrier wavelength. The array response is $[\mathbf a_N(\mathbf d)]_n=\exp(\mathrm j2\pi\mathbf p_n^T\mathbf d/\lambda)$, where $\mathbf p_n$ is the element position and $\mathrm j=\sqrt{-1}$. Thus, ephemeris enters through direction and slant range. The RIS--receiver channel $\mathbf h_{k,j}$ is quasi-static over a pass and follows an analogous Rician model~\cite{abdi2003}. Together these channels define the physical rate map; the DT later estimates candidate performance when that map is unavailable.

The RIS employs a finite codebook $\mathcal C=\{\Theta_1,\ldots,\Theta_Q\}$ defined on a direction-cosine $(u,v)$ grid with $b$-bit phase quantization, and $\mathcal Q\triangleq\{1,\ldots,Q\}$ denotes the codeword-index set. Here $\Theta_q$ is the diagonal RIS phase-shift matrix associated with codeword $q$. For codeword $q\in\mathcal Q$ in slot $t$, the received SNR of user $k$ is

\begin{equation}
\gamma_{k,j}(t;q)=\frac{P_k|\mathbf h_{k,j}^{H}\Theta_q\mathbf g_j(t)|^2}{\sigma_k^2}.
\end{equation}

Here $P_k$ denotes the transmit power allocated to receiver $k$, and $\sigma_k^2$ is its receiver-noise power. Since the $K$ representative receivers occupy orthogonal subbands, we use their mean spectral efficiency as the slot utility,

\begin{equation}
R_j(t;q)=\frac{1}{K}\sum_{k=1}^{K}\log_2\!\left(1+\gamma_{k,j}(t;q)\right).
\label{eq:slotrate}
\end{equation}

Accordingly, $R_j(t;q)$ is the physical communication utility obtained by applying the same RIS codeword $q$ to all representative receivers in slot $t$. The remaining task is therefore to choose how these codewords are scheduled over the complete pass.

\subsection{Pass-Level Scheduling Objective and Operational Information}

Let $\mathbf c_j=(c_j(1),\ldots,c_j(T_j))$ denote the RIS schedule for pass $j$, where $c_j(t)\in\mathcal Q$ selects profile $\Theta_{c_j(t)}$ in slot $t$. The feasible schedule set is $\mathcal F_j\triangleq\mathcal Q^{T_j}$, and the corresponding pass-average utility is
$U_j(\mathbf c_j)=T_j^{-1}\sum_{t=1}^{T_j}R_j(t;c_j(t))$. Thus, regardless of how a scheduler is implemented, its physical goal is to choose one valid codeword per slot so as to maximize this average rate.

For completeness, let $x_{j,t,q}\in\{0,1\}$ indicate whether codeword $q$ is selected in slot $t$. The common scheduling problem can then be written as

\begin{subequations}\label{eq:unified-problem}
\begin{align}
\max_{\{x_{j,t,q}\}}\quad & \frac{1}{T_j}\sum_{t=1}^{T_j}\sum_{q=1}^{Q}x_{j,t,q}R_j(t;q), \label{eq:unified-obj}\\
\text{s.t.}\quad & \sum_{q=1}^{Q}x_{j,t,q}=1, \quad \forall t, \label{eq:one-codeword}\\
& x_{j,t,q}\in\{0,1\}, \quad \forall t,\ q\in\mathcal Q. \label{eq:binary-codeword}
\end{align}
\end{subequations}

Constraints~\eqref{eq:one-codeword}--\eqref{eq:binary-codeword} enforce exactly one codeword in every usable slot, or equivalently $\mathbf c_j\in\mathcal F_j$. With a complete rate map, the objective separates across slots and each slot admits an independent maximizer. The challenge is to rank schedules before those rates are known.

This distinction becomes essential in the operational setting. Before pass $j$, the controller knows the ephemeris and compact deployment/pass descriptors, which we collect in $\mathbf x_j$. It also retains the history
\begin{equation}
\mathcal D_{j-1}=\{(\mathbf x_i,\mathbf c_i,\mathbf r_i)\}_{i<j},
\label{eq:history}
\end{equation}
where $\mathbf r_i$ contains ACK/CQI-derived rates only for the codewords that were actually deployed in pass $i$. Consequently, feedback is selective: rates of untried codewords are not revealed, and the complete codeword-rate map of the upcoming pass is unavailable to a deployable controller. A practical scheduling policy must therefore take the generic form $\mathbf c_j=\pi(\mathbf x_j,\mathcal D_{j-1})$, using known geometry and accumulated deployment evidence rather than full current CSI.

\eqref{eq:unified-problem} therefore defines the physical objective, whereas $\mathbf c_j=\pi(\mathbf x_j,\mathcal D_{j-1})$ defines the information-limited decision setting studied in this paper. The DT supplies the candidate scores needed to make this decision.

\begin{figure*}[!t]
\centering
\includegraphics[width=\textwidth]{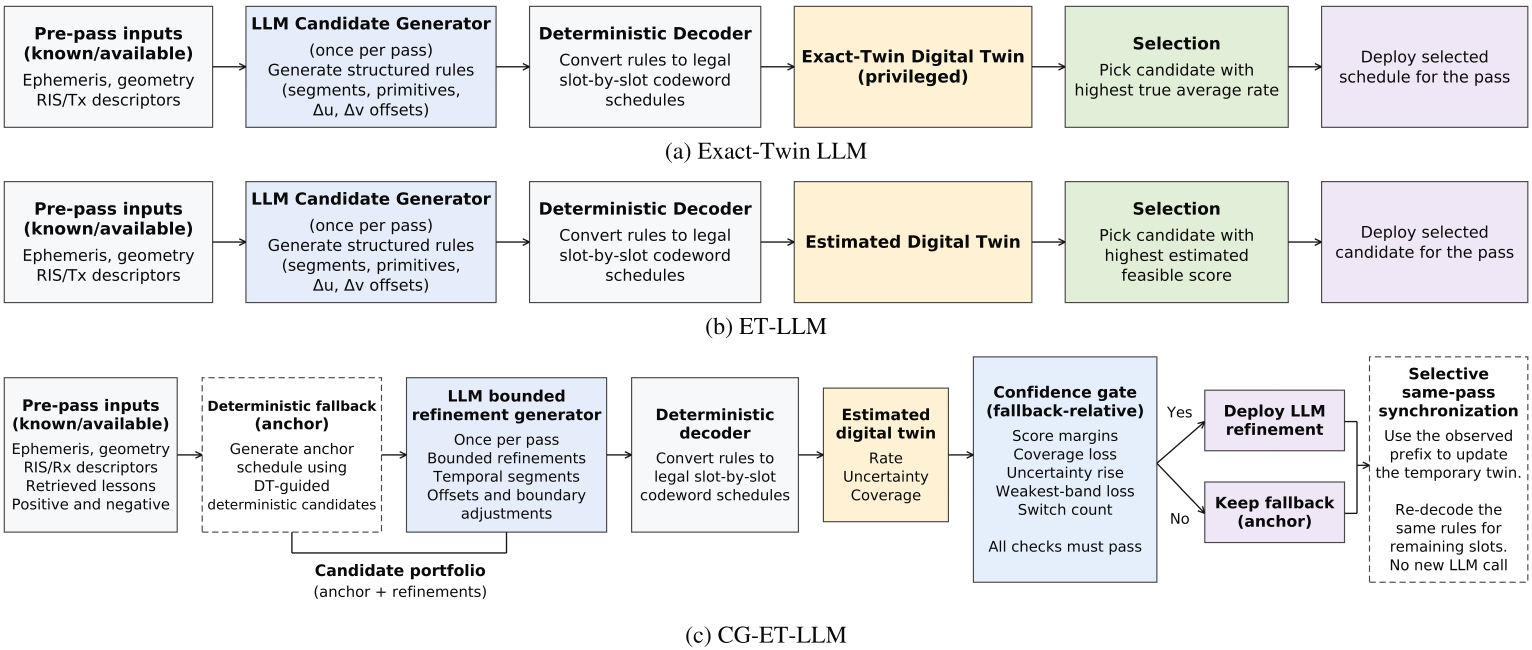}
\caption{DT-guided LLM scheduling designs.}
\label{fig:method-progression}
\end{figure*}

\section{Candidate Evaluation with Exact and Estimated Digital Twins}
Because the complete upcoming codeword-rate map is unavailable to a practical controller, the DT evaluates feasible schedules before deployment. We use a privileged exact evaluator only as a simulation reference and an estimated physics-and-feedback DT for operational scheduling, updated from measurements returned by the physical link.

\subsection{Privileged Exact-Twin Evaluator}

In simulation, the privileged evaluator is given the complete current rate map

\begin{equation}
\mathbf R_j=[R_j(t;q)]\in\mathbb R^{T_j\times Q}.
\end{equation}
For any supplied schedule $\mathbf c$, it directly looks up $R_j(t;c(t))$ and computes the true pass-average rate. The Exact-Twin ranks only the supplied candidates, whereas the full-CSI oracle in Sec.~V-A searches all codewords in every slot.

\subsection{Estimated Physics-and-Feedback Digital Twin}

The practical DT evaluates candidates without the current $T_j\!\times\!Q$ map. Before a pass, ephemeris provides satellite direction, range, and elevation, while the nominal RIS geometry provides panel incidence, array response, and the $(u,v)$ mismatch between the satellite direction and a tested codeword. These quantities form a physics prior. Because this prior cannot capture persistent deployment mismatch, such as panel-pose error, the DT calibrates it using ACK/CQI-derived rates from previously deployed codewords.

For an observed slot/codeword feedback sample $\ell$, let $\mathbf z_\ell$ collect the physics prior and compact wireless features, and let $y_\ell$ denote the achieved rate. A global calibration is then obtained through ridge regression:

\begin{equation}
\widehat{\boldsymbol\theta}=\arg\min_{\boldsymbol\theta}\sum_{\ell}\left(y_\ell-\mathbf z_\ell^T\boldsymbol\theta\right)^2+\lambda_{\mathrm{reg}}\|\boldsymbol\theta\|_2^2.
\label{eq:ridge}
\end{equation}
Here $\boldsymbol\theta$ is the calibration-coefficient vector and $\lambda_{\mathrm{reg}}\geq0$ is the ridge-regularization weight. The calibrated prediction is blended with nearby feature-space evidence and, when supported, previous observations of the same codeword. Let $d_t$ denote the mean feature distance over sampled neighbors and $n$ the calibration sample count. Slot coverage is $r_t=\min(1,n/n_{\min})\exp[-a\min(d_t,d_c)]$. The slot uncertainty score is
{
\begin{equation*}
s_t=s_{\rm res}+b\min(d_t,d_u)+c(1-r_t)+e\Delta_t,
\end{equation*}}
where $s_{\rm res}$ measures calibration residual dispersion and $\Delta_t$ is the absolute difference between physics and data predictions. Averaging $r_t$ and $s_t$ over the pass gives coverage and uncertainty. The latter is a ranking heuristic.

For candidate $\mathbf c$, the estimated DT returns predicted rate $\widehat R_j(\mathbf c)$, uncertainty $\widehat\sigma_j(\mathbf c)$, and evidence coverage $\widehat\rho_j(\mathbf c)$. These are combined as

\begin{equation}
\widehat S_j(\mathbf c)=\widehat R_j(\mathbf c)-\beta_j\widehat\sigma_j(\mathbf c)-\lambda_{\mathrm{cov},j}[1-\widehat\rho_j(\mathbf c)].
\label{eq:twin-score}
\end{equation}
The score favors predicted rate while penalizing uncertainty and weak coverage through the nonnegative weights $\beta_j$ and $\lambda_{\mathrm{cov},j}$. These penalties are stronger in a newly encountered domain and relax with feedback age $n_j$, the number of completed feedback-bearing passes in that domain; their fixed schedules are given in Sec.~V-A. Only deployed ACK/CQI updates the persistent DT. Because $\widehat S_j(\mathbf c)$ is estimated from incomplete evidence, close candidates can still be misranked, motivating the fallback-relative rule developed next.

\section{Confidence-Gated DT-Guided LLM Scheduling}

\subsection{Structured LLM Candidate Generation}

Because ephemeris is known in advance, the LLM is called during pre-pass planning rather than in the slot-level control loop. Each candidate uses a small number of temporal segments, with an interpretable scheduling primitive and local codebook offset $(\Delta u,\Delta v)$ assigned to each segment. The decoder clips offsets to valid grid positions and returns a schedule satisfying~\eqref{eq:unified-problem}. Deterministic primitives based on geometry, episodic memory, a learned geometry-relative residual, and confidence fusion provide additional candidates. Fig.~\ref{fig:method-progression} summarizes how the three designs evaluate and admit candidates.

\subsection{From Exact-Twin to Estimated-Twin (ET) Selection}

\emph{Exact-Twin LLM:} A finite archive of deterministic schedules, structured LLM proposals, and local mutations is ranked with the privileged evaluator of Sec.~III-A. It answers how well the generated portfolio could perform if candidate evaluation were exact, while still searching less broadly than the slotwise oracle.

\emph{ET-LLM:} The privileged evaluator is replaced by the estimated DT. The archive is scored using~\eqref{eq:twin-score}, and the candidate with the highest estimated feasible score is directly deployed. A ranking error can thus affect both the deployed schedule and subsequent feedback.

\subsection{Proposed CG-ET-LLM}

CG-ET-LLM keeps the same current-information restriction and estimated-DT model as ET-LLM, but changes how candidates are generated and admitted for deployment.

\emph{1) Deterministic fallback and bounded refinement:} The estimated DT first selects the best schedule from a deterministic archive; this becomes the fallback, or \emph{anchor}, $\mathbf a_j$. The LLM then receives a compact anchor summary, recent deployed outcomes, and retrieved positive/negative examples from similar situations. One call generates bounded multi-segment refinements around the anchor rather than unrestricted alternatives. Retrieval prioritizes examples from the same operating phase and similar domain age, reverting to the full pool if too few qualify. It selects examples with the highest and lowest historical gains.

\emph{2) Fallback-relative confidence gate:} A refinement should not replace the anchor merely because its estimated score is slightly larger. CG therefore forms the more conservative score

\begin{equation}
S_j^{\mathrm{cons}}(\mathbf c)=\widehat S_j(\mathbf c)-\eta_{\sigma}\widehat\sigma_j(\mathbf c)-\eta_{\rho}[1-\widehat\rho_j(\mathbf c)].
\label{eq:conservative}
\end{equation}
The nonnegative coefficients $\eta_{\sigma}$ and $\eta_{\rho}$ provide additional conservative penalties on uncertainty and missing evidence coverage, respectively. A candidate must exceed the anchor by fixed margins in both $\widehat S_j$ and $S_j^{\mathrm{cons}}$, while also satisfying limits on coverage loss, uncertainty increase, weakest-region degradation, and additional RIS switching. If $\mathcal A_j^{\mathrm{acc}}$ denotes the candidates passing these checks, deployment is

\begin{equation}
\mathbf c_j=\begin{cases}
\arg\max_{\mathbf c\in\mathcal A_j^{\mathrm{acc}}}S_j^{\mathrm{cons}}(\mathbf c), & \mathcal A_j^{\mathrm{acc}}\neq\emptyset,\\
\mathbf a_j, & \text{otherwise}.
\end{cases}
\label{eq:cg-deploy}
\end{equation}
Thus, an LLM refinement is deployed only when its estimated advantage is sufficiently supported; otherwise the anchor is retained. The gate is a confidence-aware admission mechanism rather than a formal safety guarantee.

\emph{3) Selective same-pass synchronization:} Stationary operation remains open-loop within each pass. After selected domain changes, the already transmitted prefix can update a temporary DT, which decodes and re-ranks the \emph{same} pre-generated rules for the untransmitted remainder. No second LLM call is made and no future rate is exposed. The activation rule and synchronization fraction are fixed in Sec.~V-A, while post-pass ACK/CQI updates the persistent DT.

\begin{figure}[!t]
\centering
\includegraphics[width=\columnwidth]{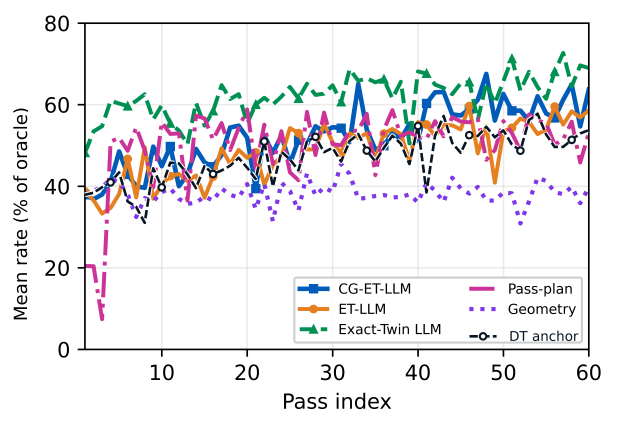}
\caption{Stationary performance over $60$ passes, normalized by the full-CSI oracle.}
\label{fig:stationary}
\end{figure}
\begin{figure*}[!t]
\centering
\includegraphics[width=\textwidth]{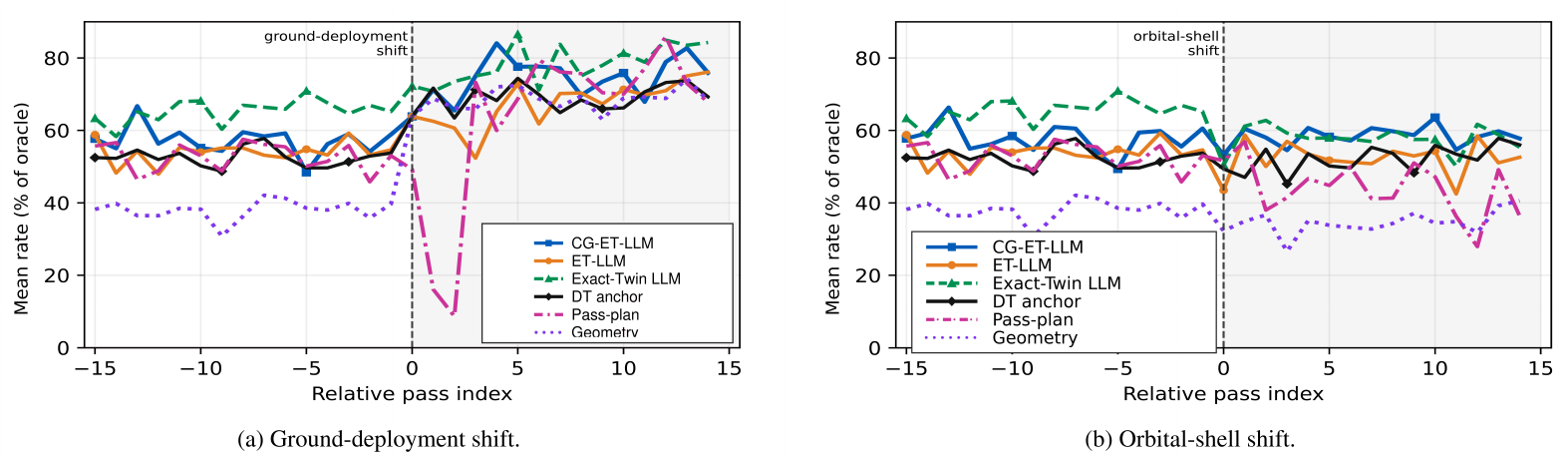}
\caption{Adaptation after $60$ pre-shift passes.}
\label{fig:shift60}
\end{figure*}
\begin{table}[!t]
\caption{Simulation and implementation parameters.}
\label{tab:params}
\centering
\footnotesize
\setlength{\tabcolsep}{3pt}
\renewcommand{\arraystretch}{1.17}
\begin{tabular}{@{}p{0.39\columnwidth}p{0.55\columnwidth}@{}}
\toprule
\multicolumn{2}{c}{\textit{Wireless / physical setting}}\\
Carrier / bandwidth & $20$ GHz / $20$ MHz\\
Orbit altitude / slot duration & $600$$\rightarrow 1200$ km / $5$ s\\
RIS / phase resolution & $12\times12$ elements / $2$ bit\\
Codebook / receivers & $12\times10$ grid ($Q=120$) / $K=5$ orthogonal subbands\\
Unknown panel-pose error & $3^{\circ}$\\
\midrule
\multicolumn{2}{c}{\textit{Digital-twin / LLM implementation}}\\
LLM invocation & DeepSeek-V4-Flash; one call per pass\\
\addlinespace[1pt]
Twin risk schedule & $\beta_j=0.10+0.18e^{-n_j/4}$\\
 & $\lambda_{\mathrm{cov},j}=0.025(1+e^{-n_j/4})$\\
Coverage and uncertainty & $n_{\min}=8$, $d_c=8$, $d_u=5$\\
 & $(a,b,c,e)=(0.35,0.08,0.20,0.30)$\\
Before calibration & $d_t=2$, $s_{\rm res}=0.35$\\
Retrieval pool & Up to 40 examples by domain age\\
Exact/ET search & $3$ bands; $4$ direct LLM schedules; $18$-candidate archive\\
CG search / retrieval & $5$ segments; $8$ residual schedules; $2$ positive $+$ $2$ negative lessons\\
\addlinespace[1pt]
CG residual bounds & $(\Delta u,\Delta v)\in\{-1,0,1\}^2$\\
 & boundary shift $\pm0.04$ about $[0.2,0.4,0.6,0.8]$\\
CG conservative score & $\eta_\sigma=0.50$; $\eta_\rho=0.02$ in~\eqref{eq:conservative}\\
\addlinespace[1pt]
CG gate tolerances & score $+0.002$; conservative score $+0.001$\\
 & coverage loss $0.05$; uncertainty rise $0.08$\\
 & weakest-region loss $0.03$; extra switches $8$\\
\addlinespace[1pt]
Same-pass synchronization & transmitted fraction $0.20$\\
 & shell shift: immediate; ground shift: after $3$ passes\\
\bottomrule
\end{tabular}
\end{table}

\section{Numerical Results and Discussion}
\subsection{Simulation Setup and Benchmarks}
We evaluate a Ka-band RIS-assisted LEO downlink with the parameters in Table~\ref{tab:params}. DeepSeek-V4-Flash is invoked once before each pass. The distance $d_t$ averages up to five distances from the local neighbor set.

\emph{Geometry} selects the beam nearest the nominal satellite direction, while \emph{Pass-plan} learns codebook offsets using Offset-LinUCB. The \emph{DT anchor} ranks only deterministic schedules. Section~IV defines the three LLM schemes.

To place all methods on a common physical scale, we also define a full-CSI oracle for evaluation only. With complete current knowledge of $R_j(t;q)$ for every codeword, it selects the best codeword independently in each slot,

\begin{equation}
c_j^{\star}(t)=\arg\max_{q\in\mathcal Q}R_j(t;q),
\label{eq:oracle-select}
\end{equation}

and achieves the pass-average rate
\begin{equation}
R_j^{\mathrm{oracle}}=\frac{1}{T_j}\sum_{t=1}^{T_j}R_j\!\left(t;c_j^{\star}(t)\right).
\label{eq:oracle}
\end{equation}
The oracle is not deployable and is not treated as a competing scheduler; it only defines the $100\%$ normalization reference. Accordingly, the normalized performance of method $m$ is $\eta_j^{(m)}\triangleq [U_j(\mathbf c_j^{(m)})/R_j^{\mathrm{oracle}}]\times100\%$. We average over five paired seeds with common scenarios and separate feedback histories. Stationary runs span 60 passes. Each shift follows 60 nominal passes and lasts 15 passes. The ground shift regenerates the ground deployment at 600~km. The shell shift increases altitude to 1,200~km while retaining the installation, panel pose, and users. The controller knows the transition time and type.

\subsection{Simulation Results and Discussion}
\emph{1) Stationary operation:} Fig.~\ref{fig:stationary} shows how repeated feedback improves scheduling. Over the final 30 passes, ET-LLM and Pass-plan both achieve about $53\%$ of the oracle rate. CG-ET-LLM achieves 57.84\%, exceeding ET-LLM by $4.66$ percentage points (pp) and the DT anchor by $6.78$ pp. The gap to Exact-Twin LLM motivates examining ranking errors within the proposed portfolio.

\begin{table}[!t]
\centering
\caption{Mean rate relative to the full-CSI oracle (\%)}
\label{tab:controls}
\footnotesize
\renewcommand{\arraystretch}{1.23}
{
\begin{tabular*}{\columnwidth}{@{\extracolsep{\fill}}lrrr@{}}
\toprule
Method & Stationary & Ground shift & Shell shift\\
\midrule
DT anchor & 51.07\% & 69.00\% & 52.15\%\\
Fixed refinements & 52.24\% & 69.67\% & 53.50\%\\
Random refinements & 52.41\% & 68.34\% & 51.25\%\\
ET-LLM & 53.19\% & 71.91\% & 53.16\%\\
\textbf{CG-ET-LLM} & \textbf{57.84\%} & \textbf{74.43\%} & \textbf{58.36\%}\\
\bottomrule
\end{tabular*}}
\end{table}
\emph{2) Candidate generation:} Table~\ref{tab:controls} reports mean per-pass rates as percentages of the full-CSI oracle, averaged over the final 30 stationary passes or 15 post-shift passes. Two controls share the gate, decoder, and synchronization rule with CG-ET-LLM. Each supplies eight five-segment refinements using either predefined rules or random sampling within the same bounds. CG-ET-LLM exceeds both controls in each setting, gaining 5.43--7.11 pp over random refinement. These comparisons include retrieval.

\begin{figure}[!t]
\centering
\includegraphics[width=\columnwidth]{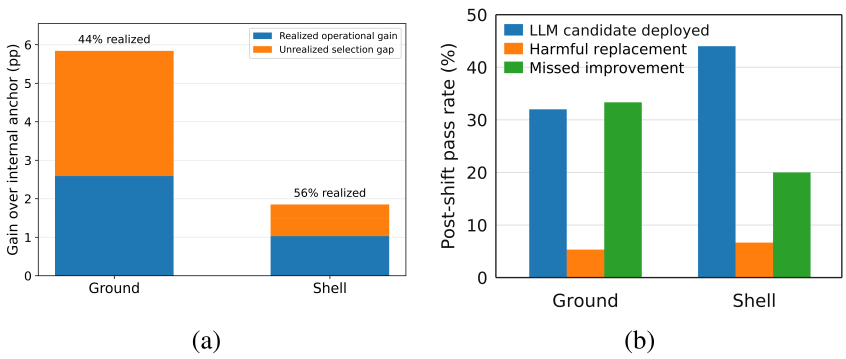}
\caption{Post-shift mechanism audit: (a) candidate headroom decomposition; (b) event frequencies over all post-shift passes.}
\label{fig:decomp}
\end{figure}

\emph{3) Adaptation after domain shifts:} After the ground change in Fig.~\ref{fig:shift60}(a), Pass-plan initially loses performance while the DT-based schemes retain a physics prior. CG-ET-LLM and ET-LLM remain close during the first few passes, with a mean gap of 2.52 pp over the full post-shift window. The orbital-shell shift in Fig.~\ref{fig:shift60}(b) produces a clearer separation, with a mean gain of 5.19 pp over ET-LLM.

\emph{4) Mechanism audit:} The audit in Fig.~\ref{fig:decomp} compares the deployed schedule with the internal fallback and the best schedule in the same portfolio. This fallback uses the proposed scheduler's own history and can differ from the independently operated DT anchor in Table~\ref{tab:controls}. The controller captures about $44\%$ of the available improvement after the ground shift and $56\%$ after the shell shift. Harmful replacements occur in 5--7\% of post-shift passes, whereas the gate retains the fallback despite a better candidate in 20--33\%. These frequencies describe the observed portfolios and cannot isolate the effect of removing the gate.

\par\indent\emph{Planning overhead:} Post-shift LLM calls average 60.0~s (ground) and 38.3~s (shell). Synchronization reuses the pre-pass proposals.

\section{Conclusion and Future Work}

We studied DT-enabled RIS codebook scheduling for blocked LEO downlinks when the complete upcoming rate map is unavailable. The estimated DT combines geometry, array physics, and feedback from deployed codewords to assess proposed schedules. CG-ET-LLM uses a deterministic fallback to limit the impact of ranking errors and reuses the same proposals when feedback becomes available during a pass. It improves mean normalized rate over ET-LLM most clearly in stationary operation and after the shell shift. Fixed and random refinements also trail the proposed procedure under the same admission rule. The audit identifies missed improvements as the more frequent error after both shifts. Future work will examine ranking-aware calibration and uncertainty estimation, isolate the contributions of retrieval and gating, and quantify the rate gains achievable under explicit feedback and planning-time budgets.

\end{document}